\documentclass[12pt,a4paper,reqno]{amsart}
\usepackage[T1]{fontenc}
\usepackage{lmodern}
\usepackage{fullpage}
\usepackage{amsmath,amssymb,amsthm,mathtools}
\usepackage{microtype,booktabs,array,graphicx,placeins,tabularx,float}
\usepackage{tikz}
\usetikzlibrary{calc,arrows.meta,patterns,positioning}
\usepackage[colorlinks=true,urlcolor=cyan,linkcolor=blue,citecolor=magenta]{hyperref}
\usepackage[numbers]{natbib}
\usepackage[all]{hypcap}
\newcommand*{\doi}[1]{\href{https://doi.org/#1}{\nolinkurl{doi:#1}}}

\theoremstyle{plain}
\newtheorem{theorem}{Theorem}[section]
\newtheorem{proposition}[theorem]{Proposition}
\newtheorem{lemma}[theorem]{Lemma}
\newtheorem{corollary}[theorem]{Corollary}
\newtheorem{observation}[theorem]{Observation}

\theoremstyle{definition}

\newtheorem{problem}[theorem]{Problem}

\theoremstyle{remark}

\newcommand{\R}{\mathbb R}
\newcommand{\PP}{\mathbb{P}}

\newcommand{\eps}{\varepsilon}

\title{Line-all-even sets in all dimensions}
\author{Daniel Kalmanovich}
\address{Department of Computer Science, Ariel University, Israel}
\email{danielk@ariel.ac.il}
\urladdr{https://danielkalmanovich.wixsite.com/website}
\author{Gabriel Nivasch}
\address{Department of Computer Science, Ariel University, Israel}
\email{gabrieln@ariel.ac.il}
\urladdr{https://www.gabrielnivasch.org/home}
\keywords{Finite point configuration, projection parity, all-even set, line-all-even set, zonotope, Hausdorff approximation, spread}
\date{}
\hypersetup{pdftitle={Line-all-even sets in all dimensions},
  pdfauthor={Daniel Kalmanovich and Gabriel Nivasch}}

\begin{document}

\begin{abstract}
A finite nonempty set in $\mathbb R^d$ is \emph{line-all-even} if, for every direction, an even number of lines parallel to that direction meet the set. We construct line-all-even sets affinely spanning $\R^d$ for every $d\ge 3$, answering a question of Francisco Santos, and disproving a conjecture from our earlier paper. Our lifting technique gives an affinely spanning example of size as small as $8\cdot 5^{d-2}$ in every dimension $d\ge 2$. A set is \emph{all-even} if the number of occupied parallel hyperplanes is even in every direction. Whether a nonempty finite all-even set exists in $\mathbb R^3$ remains open.

We also explore various asymptotic properties that families of line-all-even sets may possess. In this direction, we show:
\begin{itemize}
    \item Every set of $n$ points in $\R^2$ can be completed to an all-even set of size $O(n)$.
    \item Every zonoid in $\R^d$, including every ball and ellipsoid, is a Hausdorff limit of line-all-even sets.
    \item For every fixed $d$, there exist arbitrarily large line-all-even sets in $\R^d$ with $n$ points that have optimal spread $O\left(n^{1/d}\right)$.
\end{itemize}
\end{abstract}

\maketitle

\section{Introduction}

Does every nonempty finite point set in $\R^3$ have a one-dimensional projection of odd cardinality? Juan Benigno Seoane-Sep\'ulveda posed this question, which Francisco Santos presented at the 2026 conference \emph{Combinatorics and Geometry in Mytilene}. At the same session, Santos asked whether every finite set affinely spanning $\R^3$ has a direction parallel to an odd number of occupied lines. In our earlier paper we conjectured a positive answer to both questions \cite[Conjectures~1.2 and~2.1]{KN26}. Here we disprove our second conjecture.

Let $S\subset\R^d$ be finite and nonempty, where $d\ge 2$. For a direction $\ell\in\PP(\R^d)$, choose a nonzero vector $u\in\ell$ and write
\[
 m_S(\ell)=\bigl|\{\langle p,u\rangle:p\in S\}\bigr|,
 \qquad n_S(\ell)=|\pi_\ell(S)|,
\]
where $\pi_\ell:\R^d\to\R^d/\ell$ is the quotient map. Thus $m_S(\ell)$ counts the hyperplanes perpendicular to $\ell$ that meet $S$, and $n_S(\ell)$ counts the lines parallel to $\ell$ that meet $S$. We call $S$ \emph{all-even} if every $m_S(\ell)$ is even, and \emph{line-all-even} if every $n_S(\ell)$ is even. In the plane, $m_S(\ell)=n_S(\ell^\perp)$, so the two notions coincide. A \emph{secant direction} is one determined by two points of $S$. In every non-secant direction we have $n_S(\ell)=|S|$, so every line-all-even set must have even cardinality.

Santos observed that every all-even set in $\R^3$ is line-all-even \cite[Proposition~2.2]{KN26}. The same argument applies in every dimension $d\ge 3$: Let $\ell\in\mathbb P(\R^3)$ be a direction such that $n_S(\ell)$ is odd. Choose a non-zero vector $u\in \ell^\perp$ generically, so that distinct affine lines parallel to $\ell$ and meeting $S$ lie in distinct affine hyperplanes perpendicular to $u$. Then these hyperplanes are exactly the occupied $u$-levels of $S$, hence $m_S(u)=n_S(\ell)$, and $u$ determines an odd hyperplane direction for $S$.

An all-even set affinely must span its ambient space, since a hyperplane containing it gives a count of one. A planar all-even set embedded in $\R^3$ is line-all-even. We construct line-all-even sets that span the ambient space in every dimension.

\begin{theorem}\label{thm_LAE}
For every $d\ge 3$ there exist line-all-even sets that affinely span $\R^d$, of size as small as $8\cdot5^{d-2}$.
\end{theorem}

The proof in Section~\ref{sec_lift} lifts any affinely spanning line-all-even set in $\R^d$ to one in $\R^{d+1}$. Seoane-Sep\'ulveda's question regarding the existence of all-even sets in $\R^3$ \cite[Question~1.1]{KN26} remains open.

We next consider planar all-even sets that contain prescribed points.
\begin{theorem}\label{thm_complete}
Every set of $n$ points in $\R^2$ is contained in an all-even set of size $14n+8$.
\end{theorem}

The proof in Section~\ref{sec_AE} extends the one-moved-point technique of \cite[Lemma~6.3]{KN26} and also gives all-even sets converging to the unit disc.

By lifting and projecting we obtain further Hausdorff limits:

\begin{proposition}\label{prop_Haus_2pt}
    The set $A=\{(0,-1),(0,1)\}$ is the Hausdorff limit of all-even sets in the plane.
\end{proposition}

Recall that a \emph{zonotope} is the Minkowski sum of finitely many segments in $\R^d$. Also recall that a \emph{zonoid} is a Hausdorff limit of zonotopes. The unit ball in $\R^d$ is a zonoid (see, e.g., Bourgain, Lindenstrauss, and Milman \cite{Bourgainetal1989}).

\begin{theorem}\label{thm_Haus_zono}
    Every zonotope in $\R^d$, $d\ge 2$, is the Hausdorff limit of line-all-even sets. Hence, so is every zonoid in $\R^d$, in particular the unit ball.
\end{theorem}

The \emph{spread} of a finite set of at least two points is the ratio of the largest to the smallest distance between distinct points of the set. A packing argument gives a lower bound of order $n^{1/d}$ for the spread of any $n$-point set in $\R^d$ (see also \cite[Theorem~2]{BHS14}).
\begin{theorem}\label{thm_spread}
For every $d\ge 2$ there exist arbitrarily large line-all-even sets in $\R^d$ of spread at most $k_d n^{1/d}$, where $n$ is the number of points and $k_d$ depends only on $d$.
\end{theorem}

\section{Lifting and projecting line-all-even sets}\label{sec_lift}

In this Section we show how to lift affinely spanning line-all-even sets in $\R^d$ into affinely spanning line-all-even sets in $\R^{d+1}$.

Let us call a finite set $K\subset\R$ a \emph{lifting set} if $|K|$ is odd and $|K\cap\lambda K|$ is even for every $\lambda\neq 1$. In other words, the odd-sized set $K$ is a lifting set if every nontrivial ratio of elements of $K$ occurs an even number of times. (Note that if the ratio $-1$ occurs, then automatically it occurs an even number of times.) For example, $K=\{-16,-9,9,12,16\}$ is a lifting set. For every lifting set $K$ and every scalar $a\neq 0$, the set $aK$ is also a lifting set.

\begin{lemma}
    The lifting sets are exactly those that, after normalization, are of the form
    \begin{equation*}
        K(r_1,r_2,\ldots,r_m)=\{1,\pm r_1^{\pm 1}, \pm r_2^{\pm 1}, \ldots, \pm r_m^{\pm 1}\}
    \end{equation*}
    for some $1<r_1<\cdots<r_m$.
\end{lemma}

\begin{proof}
    Every set of the given form is a lifting set, as can be easily checked. For the other direction, suppose $K$ is a lifting set. Call an element $x\in K$ \emph{paired} if also $-x\in K$; otherwise, call $x$ \emph{unpaired}.

    We first show that there must be exactly one unpaired element. In order for $|K|$ to be odd, the number of unpaired elements must be odd, thus nonzero.

    Suppose for a contradiction that $K$ has two or more unpaired elements. Let $a$, $b$ be the largest (resp.~smallest) absolute value of an unpaired element. Consider the ratios $u=a/b$ and $-u$. Let us see how many times these ratios occur altogether as $\pm u=x/y$ for $x,y\in K$.
    \begin{itemize}
        \item If both $x$ and $y$ are paired, then $\pm x$, $\pm y$ generate $u$ twice and $-u$ twice.
        \item If $x$ is paired and $y$ is unpaired, then $\pm x$, $y$ generate $u$ once and $-u$ once.
        \item If $x$ is unpaired and $y$ is paired, then $x$, $\pm y$ generate $u$ once and $-u$ once.
        \item If both $x$ and $y$ are unpaired, then they generate exactly one of $u$, $-u$.
    \end{itemize}
    However, by the choice of $a$ and $b$, the latter case occurs exactly once. Hence, $u$ and $-u$ are generated an odd number of times altogether. This contradiction concludes the proof that $K$ contains exactly one unpaired element.

    Now normalize $K$ so that its unpaired element is $1$. We now claim that for each $\pm r\in K$, $r\neq 1$, we also have $\pm\frac{1}{r}\in K$. Let us see how many times $r$ is obtained as a ratio $r=x/y$ for $x,y\in K$.
    \begin{itemize}
        \item If both $x$ and $y$ are paired, then $\pm x$, $\pm y$ generate $r$ twice.
        \item If $y=1$ then $x=r$, so we have one contribution.
    \end{itemize}
    Hence, the ratio $r$ must also be generated one more time, by $x=1$ and $y=\frac{1}{r}$, as claimed.
\end{proof}

\begin{lemma}\label{lem_lift_K}
    Let $P\subset \R^d$ be line-all-even, and let $K$ be a lifting set. Suppose $K$ contains no three pairwise distinct elements $\alpha,\beta,\gamma$ such that $\frac{(\alpha-\beta)\gamma}{(\gamma-\alpha)\beta}=\frac{\|b-a\|}{\|c-a\|}$ for three distinct collinear points $a,b,c\in P$ with $a$ between $b$ and $c$. Then the set
    \begin{equation*}
        \widehat P = \{(kp,k) \in \R^{d+1} : p\in P, k\in K\}
    \end{equation*}
    is line-all-even.
\end{lemma}

Hence, if $P$ contains no three collinear points, then any lifting set $K$ will do. If $P$ contains collinear triples, then every choice of $r_1,r_2,\ldots,r_m$ can be applied an arbitrarily small perturbation such that $K(r_1,\ldots,r_m)$ satisfies the condition of the lemma.

\begin{figure}[tb]
\centering
\begin{tikzpicture}
  \begin{scope}[shift={(-3,0)},x=.3cm,y=.55cm]
    \foreach \y in {-1,0,1,2}{
      \draw[gray!35] (-4.6,\y)--(6.6,\y);
    }
    \foreach \x/\y in {0/-1,3/-1,-4/0,0/0,6/0,-1/1,2/1,0/2}{
      \fill (\x,\y) circle[radius=2pt];
    }
    \node at (1,-2) {$S_8$};
  \end{scope}
  \begin{scope}[shift={(2.2,0)},x={(.018cm,0cm)},
                y={(.007cm,.014cm)},z={(0cm,.13cm)}]
    \foreach \t in {-16,-9,9,12,16}{
      \draw[gray!50]
        ({-4.5*\t},{-1.4*\t},\t)--
        ({6.5*\t},{-1.4*\t},\t)--
        ({6.5*\t},{2.4*\t},\t)--
        ({-4.5*\t},{2.4*\t},\t)--cycle;
      \foreach \x/\y in {0/-1,3/-1,-4/0,0/0,6/0,-1/1,2/1,0/2}{
        \fill ({\t*\x},{\t*\y},\t) circle[radius=1.35pt];
      }
      \node[anchor=west,font=\small] at (125,0,\t) {$z=\t$};
    }
  \end{scope}
\end{tikzpicture}
\caption{The integer eight-point seed (left) and its five-layer lift
(right). Each point $(x,y)$ in the seed gives the point $(tx,ty,t)$
in the layer at height $t$.}
\label{con:figure}
\end{figure}
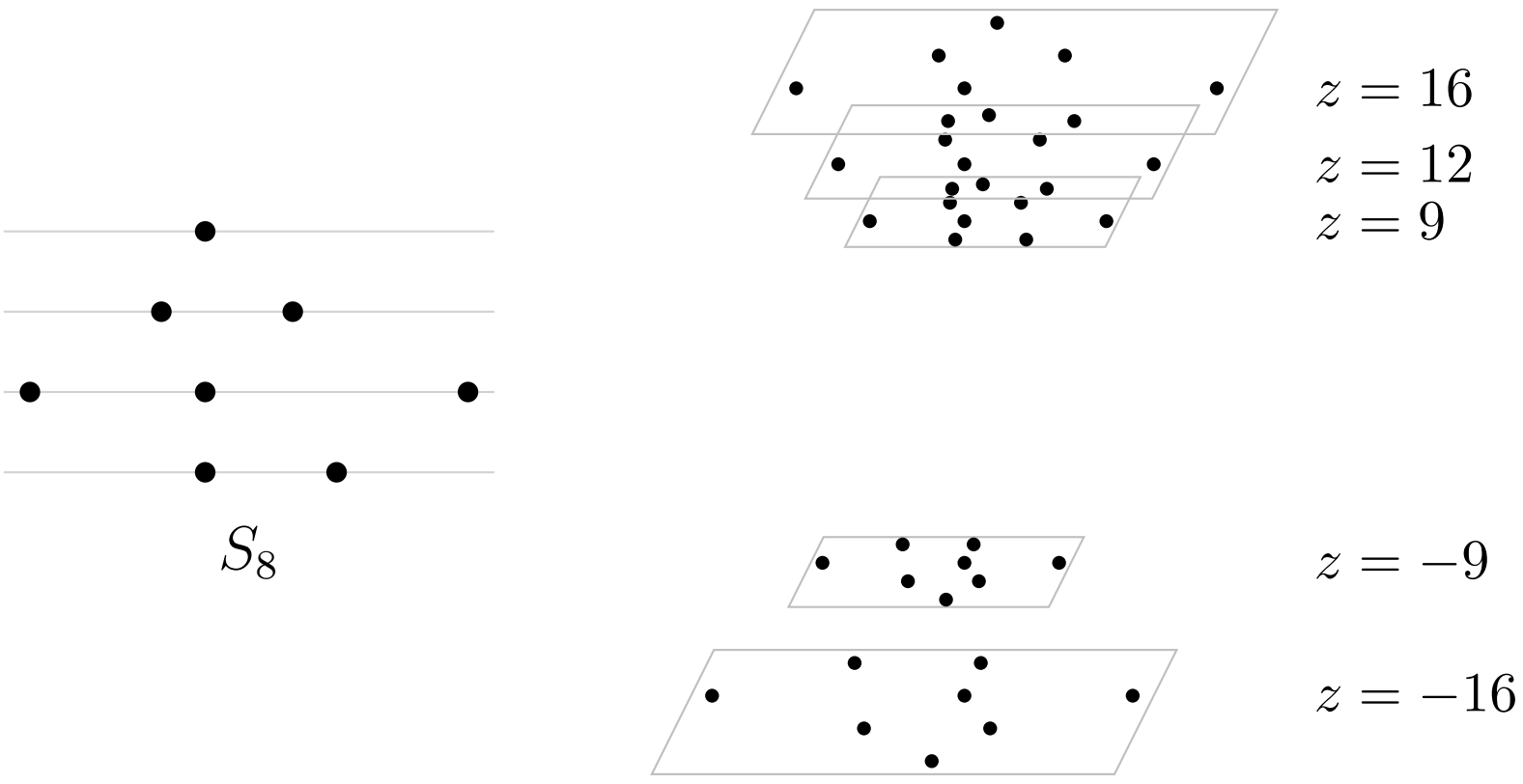

For a concrete example, taking the eight-point all-even set
\begin{equation}
    P=S_8=\{(0, -1), (3, -1), (-4, 0), (0, 0), (6, 0), (-1, 1), (2, 1), (0, 2)\}
\end{equation}
from \cite{KN26}, and taking $K=\{-16,-9,9,12,16\}$, we obtain the $40$-point integer-coordinate line-all-even set in $\R^3$ shown in Figure~\ref{con:figure}. Starting with any planar all-even set of size $8$ and repeatedly applying Lemma \ref{lem_lift_K} with lifting sets of size $5$, we obtain, for every $d\ge3$, a line-all-even set in $\R^d$ that affinely spans $\R^d$ and has $8\cdot 5^{d-2}$ points, as claimed in Theorem \ref{thm_LAE}.

\begin{proof}[Proof of Lemma \ref{lem_lift_K}]
    Denote $P=\{p_1,\ldots,p_n\}$ and $K=\{k_1,\ldots,k_m\}$, and for each $i$, $j$ denote $\widehat p_{ij}=(k_jp_i,k_j)\in \widehat P$. We call each $\widehat P_j=\{\widehat p_{ij} : 1\le i\le n\}$ a \emph{layer} of $\widehat P$. Since $|P|$ is even, $|\widehat P|$ is even. Hence, let us go over all secant directions $\ell$ determined by $\widehat P$, and verify that each one of them is an even direction.

    If $\ell$ is determined by two points $\widehat p_{ij}$ and $\widehat p_{i'j}$ from the same layer $\widehat P_j$, then $\ell$ is an even direction of each layer, so it is an even direction of $\widehat P$.
    
    Let us determine what collinearities can be formed by points from different layers. Suppose $\widehat p_{i_1j_1}$, $\widehat p_{i_2j_2}$, $\widehat p_{i_3j_3}$ are collinear with $j_1$, $j_2$, $j_3$ not all equal. Then $j_1$, $j_2$, $j_3$ must be all distinct, and exactly one of the following two options must hold:
    \begin{enumerate}
        \item $i_1=i_2=i_3$.
        \item $i_1$, $i_2$, $i_3$ are all distinct, and $p_{i_1}$, $p_{i_2}$, $p_{i_3}$ are collinear in $P$.
    \end{enumerate}
    However, the condition on $K$ in the lemma prevents the second option from occurring. Indeed, in that case relabel the points so that $p_{i_1}$ lies between $p_{i_2}$ and $p_{i_3}$, and write $\alpha=k_{j_1}$, $\beta=k_{j_2}$, and $\gamma=k_{j_3}$. Collinearity of the lifted points gives
    \begin{equation*}
        \beta(\gamma-\alpha)(p_{i_2}-p_{i_1})+\gamma(\alpha-\beta)(p_{i_3}-p_{i_1})=0.
    \end{equation*}
    Since the two difference vectors point in opposite directions, it follows that
    \begin{equation*}
        \frac{(\alpha-\beta)\gamma}{(\gamma-\alpha)\beta}
        =\frac{\|p_{i_2}-p_{i_1}\|}{\|p_{i_3}-p_{i_1}\|},
    \end{equation*}
    contrary to the hypothesis.
    
    We use the following parity observation:

    \begin{observation}\label{obs_even_even}
    Let $X\subset \R^d$ have even size, let $\ell\in\PP(\R^d)$ be a direction, and let $u_1,\ldots,u_k$ be the lines with direction $\ell$ that intersect $X$. For each $u_i$, let $c(u_i)=|X\cap u_i|$. Then $\ell$ is an even direction if and only if $c(u_i)$ is even for an even number of indices $i$.
    \end{observation}

    Now consider a direction $\ell$ determined by points $\widehat p_{ij}$ and $\widehat p_{i'j'}$ from different layers $j\neq j'$.

    If $i=i'$, then the line $u$ through these two points actually contains one point from each layer, so $c(u)=m$ is odd.

    Otherwise, $i\neq i'$. Let $r=k_j/k_{j'}$. Since $K$ is a lifting set, the pair $(j,j')$ forms part of a family of an even number of pairs of indices $(j_1,j'_1), \ldots, (j_{2a},j'_{2a})$ that generate the ratio $k_{j_b}/k_{j'_b}=r$. These $2a$ pairs of indices determine $2a$ lines $\widehat p_{ij_b}\widehat p_{i'j'_b}$ with direction $\ell$, where $u$ is one of these lines. None of these lines contain a third point of $\widehat P$.
    
    Hence, letting $u_1,\ldots,u_k$ be the lines with direction $\ell$ that intersect $\widehat P$, we have $c(u_i)=2$ for an even number of indices $i$, $c(u_i)=m$ (an odd number) for at most one index $i$, and $c(u_i)=1$ otherwise. Hence, by Observation \ref{obs_even_even}, $\ell$ is an even direction of $\widehat P$.  
\end{proof}

Sometimes we want to project our lifted sets back into $\R^d$. The following lemma is useful in such cases:

\begin{lemma}\label{lem_generic_proj}
    Let $\widehat P\subset\R^{d+1}$, $d+1\ge 3$ be line-all-even, and let $\ell\in\PP(\R^{d+1})$ be a given direction. Then there exist directions $\ell'\in\PP(\R^{d+1})$ arbitrarily close to $\ell$ such that the orthogonal projections $\pi_{\ell'}(\widehat P)\subset\R^d$ are line-all-even.
\end{lemma}

\begin{proof}
    We need a generic direction $\ell'$ such that the orthogonal projection $\pi_{\ell'}:\R^{d+1}\to\R^d$ is injective on $\widehat P$ and creates no new parallelisms among the secants of $\widehat P$. Such an $\ell'$ exists arbitrarily close to $\ell$, since $\ker(\pi_{\ell'})$ just needs to avoid the finitely many secant directions and the finitely many $2$-planes spanned by pairs of nonparallel secants.
\end{proof}

\section{Completing planar sets to all-even sets}\label{sec_AE}

In this subsection we prove Theorem \ref{thm_complete} (every finite planar set can be completed into an all-even set), as well as a special case of Theorem \ref{thm_Haus_zono} (namely, that the unit disc is the Hausdorff limit of all-even sets).

Let $I_8$ be the all-even set $I_8=(I'\setminus \{(1,0)\})\cup\{(0,1)\}$ for
\begin{equation*}
    I'=\left\{\left(\pm\frac{3}{2},\pm\frac{1}{2}\right),(\pm 5,0),(\pm 1,0)\right\}
\end{equation*}
(which is an affine transformation of $S_8$). Given a finite $Y\subset \R^+\setminus\{1,3\}$, define the set
    \begin{equation}\label{eq_fix_axis}
        I_8(Y)=I_8\cup\bigcup_{y\in Y}\left\{(\pm y,0),\left(0,\pm\frac{1}{y}\right)\right\}.
    \end{equation}
Given a finite set $P\subset (1,\infty)^2$, define
\begin{equation*}
    I_8(P)=I_8\cup\bigcup_{(a,b)\in P} \left\{(\pm a,\pm b),\left(\pm \frac{a}{b},0\right),\left(\pm\frac{a\pm 1}{b},0\right),\left(0,\pm\frac{b\pm 1}{a}\right)\right\}.
\end{equation*}

\begin{lemma}\label{lem_1moved}
    The sets $I_8$ and $I_8(Y)$ for all $Y$, are all-even. If $P\subset (1,\infty)^2$ has size $|P|=k$ and the $5k+3$ numbers
    \begin{equation*}
        1,\frac{1}{3},\frac{1}{5};\qquad\frac{b}{a},\frac{b}{a\pm 1},\frac{b\pm 1}{a}\text{ for }(a,b)\in P
    \end{equation*}
    are all distinct, then $I_8(P)$ is all-even.
\end{lemma}

\begin{proof}
    We use the one-moved-point technique of \cite[Lemma 6.3]{KN26}. Each one of these sets $S$ is obtained by taking a set $T$ that is centrally symmetric around the origin and moving one point. Furthermore, in every case, the line passing through the removed point $q$ and the added point $p$ passes through some other point in the set.

    Since $T$ is centrally symmetric and does not contain the origin, the odd directions $\ell\in\PP(\R^2)$ determined by $T$ are exactly those for which one of the lines with direction $\ell$ that cover $T$ passes through the origin. These are exactly the directions determined by opposite points of $T$.    Let $U\subset \PP(\R^2)$ be the set of such directions.

    Let us see what parity changes occur when the point $q$ is removed and point $p$ is added.
    
    Let $V\subset\PP(\R^2)$ be the set of directions that \emph{lose no line} by the removal of $q$. These are exactly the directions determined by $qr$ for $r\in T\setminus\{q\}$. Let $W\subset\PP(\R^2)$ be the set of directions that \emph{gain no line} by the addition of $p$. These are exactly the directions determined by $pr$ for $r\in T$.

    In each case we have $U=V\triangle W$, where $\triangle$ denotes symmetric difference, as Table \ref{tab_UVW} shows.

    \begin{table}
        \begin{tabular}{rccl}
            Point set & $q$ & $p$ & Slope sets\\\hline
            &&&$U=\{\pm \frac{1}{3}, 0\}$\\
            $I_8$&$(1,0)$&$(0,1)$&$V=\{\pm \frac{1}{5},\pm 1,0\}$\\
            &&&$W=\{\pm\frac{1}{3},\pm 1,\pm\frac{1}{5}\}$\\\hline
                        &&&$U=\{\pm\frac{1}{3},0,\infty\}$\\
            $I_8(Y)$&$(1,0)$&$(0,1)$&$V=\{\pm\frac{1}{5},\pm 1,0\}\cup\{\pm\frac{1}{y}:y\in Y\}$\\
            &&&$W=\{\pm\frac{1}{3},\pm 1,\pm\frac{1}{5},\infty\}\cup\{\pm\frac{1}{y}:y\in Y\}$\\\hline
            &&&$U=\{0,\infty,\pm\frac{1}{3}\}\cup\{\pm\frac{b}{a}:(a,b)\in P\}$\\
            $I_8(P)$&$(1,0)$&$(0,1)$&$V=\{\pm 1, \pm\frac{1}{5},0\}\cup\{\pm\frac{b}{a\pm 1},\pm\frac{b\pm 1}{a}:(a,b)\in P\}$\\
            &&&$W=\{\pm\frac{1}{5},\pm\frac{1}{3},\pm 1,\infty\}\cup\{\pm\frac{b\pm 1}{a},\pm\frac{b}{a},\pm\frac{b}{a\pm 1}:(a,b)\in P\}$\\\hline
            &&&$U=\{\pm(\phi-1),0\}$\\
            $G_8$, $G_{10}$ & $(1,0)$ & $(0,\phi)$ & $V=\{\pm \phi,\pm (2-\phi),0\}$\\
            &&&$W=\{\pm\phi, \pm(2-\phi),\pm(\phi-1)\}$\\\hline
            &&&$U=\{\pm\frac{\sqrt{2}}{2},0,\infty\}$\\
            $T_{12}$&$(1,0)$&$(0,1+\sqrt{2})$&$V=\{\pm(\sqrt{2}\pm1),\pm 1,0\}$\\
            &&&$W=\{\pm 1,\pm(\sqrt{2}\pm 1),\pm\frac{\sqrt{2}}{2},\infty\}$\\\hline
        \end{tabular}
        \caption{\label{tab_UVW}Proof of all-evenness of several planar sets, using the one-moved-point technique. We are assuming $Y\neq\emptyset$ and $P\neq\emptyset$. In each case we have $U=V\triangle W$.}
    \end{table}

    Hence, the removal of $q$ and the addition of $p$ makes the set all-even.
\end{proof}

\begin{proof}[Proof of Theorem \ref{thm_complete}]
    Let $P\subset\R^2$ be a given finite point set. Apply an affine transformation on $P$, if necessary, so that it satisfies the condition of Lemma \ref{lem_1moved}. Then take $I_8(P)$, and finally apply the inverse affine transformation. We obtain an all-even set which is a superset of $P$, as desired.
\end{proof}

\begin{corollary}
    There exists a sequence of all-even sets in the plane whose Hausdorff limit is the unit disc.
\end{corollary}

\begin{proof}
    Take a sequence $10\le r_1<r_2<r_3<\cdots$ of increasing radii tending to infinity. For each radius $r_i$, let $P_i = (\mathbb N\setminus\{0,1\})^2\cap B((0,0),r_i)$. Slightly perturb $P_i$ so that it satisfies the condition of Lemma \ref{lem_1moved}, and let $S_i=I_8(P_i)$. By the choice of $P_i$, we have $S_i\subset B((0,0),r_i)$. Finally, scale down $S_i$ by a factor of $r_i$.
\end{proof}

The one-moved-point technique also proves all-evenness of the following sets $G_8$ and $G_{10}$ involving the golden ratio $\phi=(1+\sqrt 5)/2$, as well as the following set $T_{12}$ involving~$\sqrt 2$:
\begin{align*}
    G_8 &= (G'\setminus\{(1,0)\})\cup\{(0,\phi)\}\qquad\text{where}\\
    G'&=\{(\pm\phi,\pm 1),(\pm\phi^2,0),(\pm1,0)\},\\
    G_{10} &= G_8\cup \{(\pm\phi^3,0)\}.
\end{align*}
\begin{align*}
    T_{12} &=(T'\setminus\{(1,0)\})\cup\{(0,1+\sqrt 2)\},\qquad\text{where}\\
    T'&=\{(\pm\sqrt 2,\pm 1),(0,\pm 1),(\pm(3+2\sqrt 2),0),(\pm(2+\sqrt 2),0),(\pm 1,0)\}.
\end{align*}
(See Table \ref{tab_UVW} again.)

\section{Hausdorff limits and spread}\label{sec_Haus_spread}

\subsection{Hausdorff approximation by line-all-even sets}

We now prove that the set $A=\{(0,\pm 1)\}$ is the Hausdorff limit of all-even sets in the plane:

\begin{proof}[Proof of Proposition \ref{prop_Haus_2pt}]
    Take a base all-even set $P\subset\R^2$. Given $\eps>0$, shrink and translate $P$ so that it is contained in a disc of radius $\eps$ around $(0,1)$. Apply Lemma \ref{lem_lift_K},  using a lifting set $K(r_1)$ with $r_1$ sufficiently close to $1$ in terms of $\eps$. Then apply a projection close enough to the vertical one, using Lemma \ref{lem_generic_proj}.
\end{proof}

We now prove that every zonotope in $\R^d$ is the Hausdorff limit of line-all-even sets:

\begin{proof}[Proof of Theorem \ref{thm_Haus_zono}]
    Let $d\ge 2$. We first observe that if a compact set $C=-C\subset\R^d$ is a Hausdorff limit of line-all-even sets, then so is $C\oplus\{-v,v\}$ for every $v\in\R^d$, where $\oplus$ denotes Minkowski sum. To see this, take a line-all-even set $P$ close to $C$ and translate it by $v$. Apply Lemma \ref{lem_lift_K} with an admissible lifting set $K(r)$, where $r>1$ is sufficiently close to $1$, and then apply Lemma \ref{lem_generic_proj} with a projection sufficiently close to the vertical one. Identifying the projection space with $\R^d$, the resulting line-all-even set can be made arbitrarily close to
    \begin{equation*}
        (P+v)\cup(-P-v).
    \end{equation*}
    Its Hausdorff distance from $(C+v)\cup(C-v)=C\oplus\{-v,v\}$ is at most the Hausdorff distance from $P$ to $C$.

    By translation, we may assume that the given zonotope is $Z=s_1\oplus\cdots\oplus s_k$, where each segment $s_i$ is centered at the origin, having endpoints $p_i\in\R^d$ and $-p_i$. Let $Z_0=\{0\}$ and $Z_i=s_1\oplus\cdots\oplus s_i$ for $1\le i\le k$. The set $Z_0$ is a Hausdorff limit of line-all-even sets, obtained by shrinking a planar all-even set embedded in $\R^d$. Suppose inductively that $Z_i$ is a Hausdorff limit of line-all-even sets.

    Fix $M=2^J$ and put $q=p_{i+1}/M$. For $0\le j\le J$, define the symmetric grid
    \begin{equation*}
        D_j=\{(2h-2^j+1)q:0\le h<2^j\}.
    \end{equation*}
    Then $D_0=\{0\}$ and
    \begin{equation*}
        D_j=D_{j-1}\oplus\{-2^{j-1}q,2^{j-1}q\}\qquad (1\le j\le J).
    \end{equation*}
    Since every $Z_i\oplus D_j$ is centrally symmetric, repeated application of the observation shows that each is a Hausdorff limit of line-all-even sets. Moreover, $D_J$ lies in $s_{i+1}$, and every point of $s_{i+1}$ is within $\|p_{i+1}\|/M$ of $D_J$. Choosing a line-all-even set within Hausdorff distance $1/M$ of $Z_i\oplus D_J$ therefore gives a set within distance $(1+\|p_{i+1}\|)/M$ of $Z_{i+1}$. Letting $M$ tend to infinity completes the induction.

    Finally, if zonotopes $Z_n$ converge in Hausdorff distance to a zonoid, choose a line-all-even set within distance $1/n$ of each $Z_n$. These sets converge to the same zonoid.
\end{proof}

\subsection{Line-all-even sets of optimal spread}

We now construct, for every $d\ge 2$, arbitrarily large line-all-even sets $S\subset \R^d$ with spread at most $k_dn^{1/d}$, where $n=|S|$ and $k_d$ is a constant depending only on $d$:

\begin{proof}[Proof of Theorem \ref{thm_spread}]
    By induction on $d$. For $d=2$, recall that every set of the form $P_{3(4m+1)}\setminus P_3$, where $P_n=\{(\cos\frac{2\pi i}{n},\sin\frac{2\pi i}{n}):0\le i<n\}$, is an all-even set. (This observation is attributed to to Davide Ravasini in \cite[note added in proof]{Leonettietal2023}; see also \cite[Lemma 6.1]{KN26}.) Let $A$ be one such all-even set, containing roughly $\sqrt n$ points.  Apply Lemma \ref{lem_lift_K} on $A$, using a lifting set $K=K(r_1,\ldots,r_\ell)$ with $\ell=\sqrt n$, where each $r_i$ is close enough to $1+i/\ell$. Then apply a projection close enough to the vertical one, using Lemma \ref{lem_generic_proj}. Since $m$ is odd, points of $-kA$ fall midway between points of $kA$ for $\{k,-k\}\in K$. We obtain a point set roughly uniformly-distributed inside an annulus of inner radius $1/2$ and outer radius $2$: The minimum distance between points is $\Theta(1/\sqrt{n})$, and the maximum distance is $\Theta(1)$, as desired.

    For the induction step, we proceed similarly, but without re-projecting: Let $A\subset\R^{d-1}$ be a line-all-even set centered at the origin, with size $|A|=\Theta(n^{(d-1)/d})$, smallest distance $\Theta(n^{-1/d})$, and largest distance $\Theta(1)$. Apply Lemma \ref{lem_lift_K} using a lifting set $K=K(r_1,\ldots,r_\ell)$ with $\ell=n^{1/d}$, where each $r_i$ is close enough to $1+i/\ell$. The resulting set $\widehat A\subset \R^d$ has size $\Theta(n)$, minimum distance $\Theta(n^{-1/d})$, and maximum distance $\Theta(1)$, as desired.
\end{proof}

\section{Further results and open problems}\label{sec_concl}

We state several further results that provide context for the open problems posed in this section. We omit the proofs.

We have constructed a non-planar line-all-even set in $\R^3$ of size $40$. On the other hand, every line-all-even set that spans $\R^3$ must have at least $10$ points \cite[remark after Theorem 8.1]{KN26}.

\begin{problem}
What is the smallest cardinality of a non-planar line-all-even set in $\R^3$?
\end{problem}

As we have seen, every $n$-point set in the plane can be completed into an all-even set by adding $13n+8$ points. On the other hand, sometimes it is necessary to add $(\sqrt 2-1) n-O(1)$ points: Let $P\subset\R^2$ be an $n$-point set whose $\binom{n}{2}$ secant directions are all distinct. In order for $Q=P\cup T$ to be all even, no direction in $\PP(\R^2)$ can be singly-determined by $Q$. Hence, every secant direction of $P$ must have another collinear pair $xy$, with either $x,y\in T$, or $x\in T$ and $y\in P$. Letting $t=|T|$, we obtain $tn+\binom{t}{2}\ge\binom{n}{2}$. Hence, $t\ge (\sqrt 2-1)n-O(1)$.

We have a more involved argument, which shows that sometimes it is necessary to add $n$ points. We also have a proof that every $n$-point set $P\subset\R^3$ can be completed into a line-all-even set by adding $O(n^2)$ points.

\begin{problem}
What is the smallest $f_d(n)$ such that every $n$-point set in $\R^d$ can be completed into a line-all-even set by adding at most $f_d(n)$ points?
\end{problem}

We have seen that every zonotope and zonoid in $\R^d$ is the Hausdorff limit of line-all-even sets. We have constructions of polytopes in $\R^3$ which are not zonotopes but are Hausdorff limits of line-all-even sets.

\begin{problem}
Which other compact sets are Hausdorff limits of line-all-even sets? In particular, is a filled triangle in the plane the Hausdorff limit of all-even-sets?  
\end{problem}

Combining the themes of Hausdorff approximation and optimal spread, we ask:

\begin{problem}
Is the unit ball the Hausdorff limit of line-all-even sets of spread $c_dn^{1/d}$ for some constant $c_d$?
\end{problem}

Our construction shows that there exist non-planar sets in $\R^3$ with only finitely many odd plane directions: Since a nongeneric plane direction is determined by two nonparallel vectors, each one of which is determined by two points, every line-all-even set in $\R^3$ has at most $O(n^4)$ odd plane directions. The following proposition shows that, in fact, every line-all-even set in $\R^3$ has at most $O(n^3)$ odd plane directions:

\begin{proposition}\label{prop_3noncol}
    Let $S\subset\R^3$ be line-all-even. Then, for every odd plane direction $\ell\in\PP(\R^3)$ there must exist a plane $\pi$ perpendicular to $\ell$ that contains three non-collinear points of $S$.
\end{proposition}

\begin{proof}
    Let $|S|=n$, so $n$ is even. Let $\pi_1,\ldots,\pi_k$ be the planes perpendicular to $\ell$ that intersect $S$, with $k$ odd. Suppose for a contradiction that each $\pi_i$ contains collinear points. Let $u_i\in\PP(\R^3)$ be the direction of the line containing the points in each $\pi_i$.

    Let us count the total number of lines with directions in $\{u_1,\ldots,u_k\}$ that intersect $S$. Let $m$ be the number of distinct directions, so $m\le k$. Each point of $S$ contributes $1$ for $m-1$ directions. There are $k$ additional lines. Thus, the total number of lines is $n(m-1) + k$, an odd number. Contradiction.
\end{proof}

Furthermore, we have a construction of $n$-point line-all-even sets in $\R^3$ which affinely span $\R^3$ but have only $O(n^2)$ odd plane directions.

\begin{problem}
    Do there exist arbitrarily large non-planar $n$-point line-all-even sets in $\R^3$ that have at most $C$ odd plane directions, for some constant $C$?
\end{problem}

The main open problem is whether this constant $C$ can be brought down to $0$.

\subsection*{Acknowledgements}
We thank Francisco Santos and Juan Benigno Seoane-Sep\'ulveda for useful discussions.
We used an LLM for computational exploration, algebraic checks, and editorial assistance. Some of the constructions arose through extended discussions with the model. The research directions were provided by the authors.

\bibliographystyle{plainnat}
\bibliography{LAE_sets_arXiv}

\end{document}